\ifx\XeTeXrevision\undefined\pdfoutput=1\fi
\documentclass[11pt,a4paper]{article}

\usepackage[utf8]{inputenc}
\usepackage[T1]{fontenc}
\usepackage{amsmath,amssymb,amsfonts,amsthm}
\usepackage{geometry}
\usepackage{graphicx}
\usepackage{booktabs}
\usepackage{tabularx}
\usepackage{xcolor}
\usepackage{tcolorbox}
\usepackage{float}
\usepackage{flafter}
\usepackage{placeins}
\usepackage{microtype}
\usepackage{cite}
\usepackage{lineno}
\usepackage{hyperref}

\theoremstyle{plain}
\newtheorem{proposition}{Proposition}
\newtheorem{corollary}{Corollary}
\theoremstyle{definition}
\newtheorem{remark}{Remark}

\definecolor{nasablue}{RGB}{11,61,145}
\definecolor{darkslate}{RGB}{15,23,42}
\definecolor{bioemerald}{RGB}{5,150,105}
\definecolor{deepred}{RGB}{220,38,38}

\hypersetup{
    colorlinks=true,
    linkcolor=nasablue,
    citecolor=nasablue,
    urlcolor=nasablue,
    pdftitle={Artificial intelligence, energy demand, and territorial governance: A cybernetic threshold framework for data center expansion},
    pdfauthor={Francisco Reyne-Pugh}, pdfcreator={}, pdfproducer={}
}

\title{\textbf{\Large Artificial intelligence, energy demand, and territorial governance: A cybernetic threshold framework for data center expansion}}

\author{\textbf{Francisco Reyne-Pugh} \\[0.4em]
{\small Independent Researcher, Lampa, Santiago Metropolitan Region, Chile} \\
{\small Email: \href{mailto:f.reyne@uandresbello.edu}{f.reyne@uandresbello.edu} \quad|\quad ORCID: \href{https://orcid.org/0000-0003-2399-8531}{0000-0003-2399-8531}}}

\date{}

\begin{document}

\maketitle

\begin{abstract}
Artificial intelligence (AI) data centers place growing strain on urban and peri-urban power grids, municipal water supplies, and land, yet current siting forecasts and sustainability checklists remain largely static, leaving local planners blind to nonlinear tipping points. This study develops a coupled nonlinear dynamical framework for territorial data-center governance that integrates Lotka--Volterra community--infrastructure dynamics, saturating Ashby regulatory buffers, shock-recovery simulations, and empirical siting diagnostics. The analysis establishes four results for sustainable urban and regional planning: coupled governance yields superlinear marginal returns rather than diluting as AI scales whenever net local support exceeds resource interference; a critical saturation damping bound stabilizes municipal infrastructure after abrupt external shocks, even when compute capacity expands three times faster than institutional adaptation; a boundary corollary demonstrates that material dependence on human institutions (allopoiesis) is a strict precondition for cybernetic control, because autonomous self-provisioning collapses municipal regulatory authority abruptly; and an empirically testable municipal cross-elasticity metric separates extractive siting from symbiotic urban integration. Together, these thresholds translate qualitative resilience principles into staged permitting tied to verified grid headroom, closed-loop cooling, community benefits, and enforceable limits on autonomous resource acquisition.
\end{abstract}

\vspace{0.5em}

\section{Introduction: Infrastructural Transitions and Anticipatory AI Governance}

The integration of large-scale Artificial Intelligence (AI) into human societies and regional economies constitutes a material, infrastructural transition rather than a purely algorithmic shift \cite{zhu2026artificial, razmjoo2026role}.
Hyperscale data centers draw electricity and potable water from regional municipal grids, competing directly with host communities for essential utilities \cite{zhu2026artificial, mytton2021data, li2025making, devries2023growing}.
Algorithmic automation substitutes routine professional tasks faster than educational and retraining institutions can respond \cite{acemoglu2019automation}.
These transitions unfold under persistent external shocks---energy price spikes, supply-chain bottlenecks, financial volatility, and institutional crises---that push sociotechnical systems away from equilibrium \cite{scheffer2001catastrophic, liu2021solving} and risk reproducing territorial ``green sacrifice zones'' \cite{brandajs2026geographies}.

While earlier human--computer interaction and hybrid-intelligence analyses emphasize tight coupling and design trade-offs rather than frictionless separation \cite{licklider1960man, peeters2021hybrid}, empirical research documents uneven public perceptions of AI \cite{sartori2023minding} while critical political-economy scholarship highlights structural data and value extraction \cite{verdegem2022dismantling}.
Meanwhile, complete resource decoupling remains a useful design benchmark but not a realistic starting point for planetary-scale AI deployment given empirical limits on absolute resource decoupling \cite{haberl2020systematic, freitag2021real}.

Crucially, recent energy-transition scholarship highlights the urgency of this gap without yet providing dynamic governance thresholds. For instance, Zhu and Ma \cite{zhu2026artificial} examine how AI reshapes future power systems and call for equitable governance, while Razmjoo et al.\ \cite{razmjoo2026role} compare national AI--energy strategies across planning frameworks. Concurrently, Brandajs et al.\ \cite{brandajs2026geographies} demonstrate how rapid energy-infrastructure siting creates territorial ``green sacrifice zones,'' and Lee et al.\ \cite{lee2025artificial} link AI expansion to labor-supply shifts in the new energy system. However, these 2025--2026 studies rely on comparative policy reviews, qualitative case diagnostics, or linear econometric associations; they leave unanswered \textit{what threshold of mutualistic support ($\beta$) offsets non-zero grid, water, and labor friction ($\alpha > 0$)} and \textit{what critical saturation damping ($s_c$) prevents rapid data-center rollout ($r_{AI} = 3 r_H$) from triggering localized grid overload}. Resolving those two dynamic questions is the specific analytical leap of this article.

This gap between idealized ecological decoupling and messy material reality raises three foundational questions for energy and territorial governance:
\begin{enumerate}
    \item \textbf{The Imperfection Question:} How much competitive friction ($\alpha > 0$) over jobs, budgets, and physical utilities can a human--AI ecosystem tolerate before crossing a tipping point into human displacement?
    \item \textbf{The Crisis Resilience Question:} When an external shock---such as a recession or an abrupt automation wave---pushes society far away from equilibrium, what structural conditions guarantee recovery rather than irreversible decline?
    \item \textbf{The Overheating Question:} If mutual dependence between human institutions and AI systems grows too rapidly, how can governance architectures prevent runaway feedback loops and infrastructural bubbles?
\end{enumerate}

To answer these questions without obscuring the underlying social and physical mechanisms behind opaque mathematical formalism, this article translates ecological resilience theory \cite{holling1973resilience, scheffer2001catastrophic} and W. Ross Ashby's cybernetics \cite{ashby1956introduction, conant1970every} into a transparent, visual, and policy-actionable framework. Rather than demanding an unattainable utopia of zero competition, the model demonstrates that sustainable coexistence is governed by a simple net-balance threshold, a gravitational basin of attraction, and progressive cybernetic saturation valves.

Clarifying the methodological demarcation of this approach, the present study does not claim that a two-dimensional macroscopic dynamical system captures every granular institutional, ethnographic, or cultural nuance of human societies. Rather, in the systems cybernetics and ecological resilience traditions of Ashby, Meadows, and Holling \cite{ashby1956introduction, meadows2008thinking, holling1973resilience}, the model provides an irreducible minimal dynamical framework of requisite variety designed to formally establish topological basin boundaries, shock-recovery resilience, and regulatory circuit breakers that static qualitative checklists inherently fail to perceive.

To demarcate inherited tools from original results, Lotka--Volterra dynamics, Holling saturation, Ashby buffers, and Varela's allopoiesis serve strictly as the standard formal language. Rather than presenting classical equilibrium or basin properties as new theorems, this paper delivers four contributions centered on three original analytical bounds and one empirical diagnostic absent from recent AI--energy studies \cite{zhu2026artificial, razmjoo2026role}:
\begin{enumerate}
    \item \textbf{The Allopoietic Boundary Condition (Precondition for Ashby Control):} Classical cybernetics implicitly assumes that the regulator permanently controls the material supply interface of the regulated system. Extending that premise with Varela's allopoietic--autopoietic distinction, Corollary~\ref{cor:allopoietic_boundary} identifies the exact scale limit ($K_{AI}^{\text{crit}}$) beyond which autonomous resource acquisition neutralizes institutional buffers and collapses regulator leverage.
    \item \textbf{Superlinear Governance Returns and Speed-Asymmetry Damping:} At the coupled equilibrium $E^* = (N_H^*, N_{AI}^*)$, the framework derives a superlinear marginal return on regulation ($\partial N_H^*/\partial \gamma_{12} = N_{AI}^*/(1-\gamma_{12}\gamma_{21})$) amplified by mutualistic feedback---showing governance pays disproportionately more as AI scales---alongside a critical saturation damping bound ($s_c$) that prevents overload even when compute expands three times faster than institutional adaptation ($r_{AI} = 3 r_H$).
    \item \textbf{Testable Municipal Governance Metrics:} Operationalizing the theory beyond static risk checklists, the analysis formulates two empirically verifiable diagnostics: the municipal resource cross-elasticity ($\mathcal{E}_{\text{mun}}$) to separate extractive siting from symbiotic integration, and the critical slowing-down recovery scaling ($\tau_{\text{rec}}$) to measure proximity to systemic overheating, complemented by shock-recovery basin simulations (e.g., an abrupt $-40\%$ disruption).
    \item \textbf{Territorial Governance and Land-Use Thresholds:} Extending these dynamic bounds to territorial siting \cite{brandajs2026geographies}, the paper maps concrete land-use caps, closed-loop cooling covenants, and community benefit agreements (Table~\ref{tab:governance_matrix}) to prevent territorial sacrifice zones and utility displacement.
\end{enumerate}

The remainder of this article is structured as follows: Section~\ref{sec:friction_balance} introduces the Net Symbiotic Balance Rule ($\beta > \alpha$, Proposition~\ref{prop:imperfect_coexistence}) alongside a twin-municipality thought experiment (Section~\ref{sec:gedankenexperiment}) illustrating how coexistence survives imperfect transitions. Section~\ref{sec:phase_portraits} calibrates the baseline parameters and maps the three governance zones (Figure~\ref{fig:phase_portraits}), delineating the extractive regime, the sustainable coexistence basin, and the overload zone. Section~\ref{sec:overheating_buffers} addresses the danger of technological overheating, introducing Ashby Cybernetic Buffers (Proposition~\ref{prop:buffer_safety} and Figure~\ref{fig:overheating_buffers}) to cap runaway amplification. Section~\ref{sec:policy_discussion} translates these principles into institutional diagnostics, examining regulatory capture dilemmas (Section~\ref{sec:limitations_dilemmas}) and formalizing testable empirical predictions and operational propositions (Proposition~\ref{prop:empirical_prediction}, Section~\ref{sec:falsifiable_predictions}). Finally, Section~\ref{sec:conclusion} concludes the study.

\section{Analytical Framework and Model: The Net Symbiotic Balance Rule}
\label{sec:friction_balance}

In classical population ecology, Gause's Competitive Exclusion Principle states that two species competing exclusively for the exact same limiting resource cannot coexist indefinitely \cite{gause1934struggle, hardin1960competitive}. However, natural and industrial ecosystems rarely consist of pure competition or pure cooperation in isolation \cite{hutchinson1957concluding, bascompte2003nested, mougi2012diversity}. Instead, interacting systems simultaneously generate \textbf{competitive friction} (where one subsystem consumes resources or roles needed by the other) and \textbf{mutualistic support} (where one subsystem expands the productive or regulatory capacity of the other) \cite{lotka1925elements, volterra1926variazioni, strogatz2018nonlinear}.

Table~\ref{tab:lit_positioning} positions this framework directly against recent AI--energy studies and foundational cybernetics.

\begin{table}[H]
\centering
\scriptsize
\setlength{\tabcolsep}{3.5pt}
\caption{Positioning Relative to Prior AI--Energy Governance and Classical Cybernetics.}
\label{tab:lit_positioning}
\begin{tabularx}{\textwidth}{>{\raggedright\arraybackslash}Xccccc}
\toprule
\textbf{Study / Tradition} & \textbf{Friction} & \textbf{Rising} & \textbf{Buffer} & \textbf{Allopoietic} & \textbf{Testable} \\
 & \textbf{($\beta>\alpha$)} & \textbf{Return} & \textbf{($s_c$)} & \textbf{Bound} & \textbf{($\mathcal{E}_{\text{mun}}$)} \\
\midrule
Zhu \& Ma \cite{zhu2026artificial}; Razmjoo et al.\ \cite{razmjoo2026role} & -- & -- & -- & -- & -- \\
Brandajs et al.\ \cite{brandajs2026geographies}; Lee et al.\ \cite{lee2025artificial} & Partial & -- & -- & -- & Partial \\
Ashby \cite{ashby1956introduction}; Varela et al.\ \cite{varela1974autopoiesis} & -- & -- & Partial & Partial & -- \\
\textbf{This Study} & \textbf{Yes} & \textbf{Yes} & \textbf{Yes} & \textbf{Yes} & \textbf{Yes} \\
\bottomrule
\end{tabularx}
\end{table}

To represent this dual reality in plain terms, consider two macroscopic indicators:
\begin{itemize}
    \item \textbf{Human Societal Capacity ($N_H$):} An aggregate measure of human economic flourishing, institutional agency, employment quality, and civic well-being, which in the absence of AI is bounded by a baseline carrying capacity $K_H > 0$.
    \item \textbf{AI Infrastructural Capacity ($N_{AI}$):} The deployed scale of computational systems, algorithmic logistics, and automated services, bounded in isolation by a baseline physical and energetic capacity $K_{AI} > 0$ (representing the pre-existing hardware stock and commercial compute capacity supportable by legacy power contracts prior to municipal co-evolution).
\end{itemize}

When AI is deployed across a society, its impact on human capacity $N_H$ is the sum of two opposing forces: a \textbf{competitive friction rate $\alpha_{12} \ge 0$} (measuring how much each unit of AI crowds out human labor, municipal water, or electrical budgets) and a \textbf{symbiotic support rate $\beta_{12} \ge 0$} (measuring how much each unit of AI expands human productivity, medical care, scientific discovery, and ecological management). Reciprocally, human society exerts both a regulatory/resource friction $\alpha_{21} \ge 0$ and a foundational teleological, data, and institutional support $\beta_{21} \ge 0$ upon AI infrastructure \cite{gabriel2020artificial, saetra2020shallow, behdadi2020normative}.

Defining the \textbf{Net Symbiotic Dividend} as the simple difference between support and friction,
\[
\gamma_{12} = \beta_{12} - \alpha_{12}, \qquad \gamma_{21} = \beta_{21} - \alpha_{21},
\]
the co-evolution of human societal capacity and AI infrastructure is governed by the balance equation:
\begin{equation}
\label{eq:net_balance}
\frac{dN_H}{dt} = r_H N_H \left( 1 - \frac{N_H}{K_H} + \gamma_{12}\frac{N_{AI}}{K_H} \right), \qquad
\frac{dN_{AI}}{dt} = r_{AI} N_{AI} \left( 1 - \frac{N_{AI}}{K_{AI}} + \gamma_{21}\frac{N_H}{K_{AI}} \right)
\end{equation}
where $r_H > 0$ and $r_{AI} > 0$ denote the respective adaptation speeds of human institutions and computational technology ($r_{AI} > r_H$, calibrated conservatively at $r_{AI} = 3 r_H$).

Equation~\eqref{eq:net_balance} yields a remarkably clear institutional insight: \textbf{a society does not need to eliminate all technological friction ($\alpha_{12} = 0$) to avoid human displacement}. What determines whether humanity flourishes or declines is the sign of the net dividend $\gamma_{12} = \beta_{12} - \alpha_{12}$:

\begin{enumerate}
    \item \textbf{The Extractive Regime ($\alpha_{12} > \beta_{12} \implies \gamma_{12} < 0$):} When AI deployment is structured primarily to cut payrolls and extract municipal energy and water without reinvesting in human capability, competitive friction outweighs support. Each expansion of $N_{AI}$ shrinks the effective space available for $N_H$.
    \item \textbf{The Net Symbiotic Regime ($\beta_{12} > \alpha_{12} \implies \gamma_{12} > 0$):} Even when substantial friction exists ($\alpha_{12} > 0$), if institutional design ensures that the productivity, healthcare, educational, and environmental gains delivered by AI exceed its resource and labor displacement costs ($\beta_{12} > \alpha_{12}$), the net coefficient $\gamma_{12}$ remains strictly positive.
\end{enumerate}

Importantly, the dynamical formulation of Equation~\eqref{eq:net_balance} exhibits structural scale-invariance across three nested sociotechnical levels:
\begin{enumerate}
    \item \textbf{The Municipal/Regional Level:} Where $N_H$ reflects local public utility access, municipal budgets, and localized job markets, while $N_{AI}$ denotes physical data centers competing for local power substations and potable water tables.
    \item \textbf{The National/Macroeconomic Level:} Where $N_H$ captures aggregate workforce task shares, social safety nets, and institutional retraining programs, while $N_{AI}$ represents commercial and industrial algorithmic deployment across economic sectors.
    \item \textbf{The Global/Planetary Level:} Where $N_H$ encompasses aggregate human agency and labor flourishing, while $N_{AI}$ spans planetary computational clusters, constrained by global biosphere energy boundaries ($K_{AI}$) and worldwide task automation rates ($\alpha_{12}$).
\end{enumerate}
Whether evaluated in an individual industrial town or across the global macroeconomy, the Net Symbiotic Balance Rule ($\beta_{12} > \alpha_{12}$) establishes that long-term coexistence requires generative task augmentation to strictly exceed competitive substitution.

\subsection{A Thought Experiment: The Tale of Two Twin Municipalities}
\label{sec:gedankenexperiment}

To see why the sign of the net dividend $\gamma_{12} = \beta_{12} - \alpha_{12}$ governs the long-term fate of human flourishing rather than the absolute absence of friction, consider a thought experiment (a \textit{gedankenexperiment}) involving two identical industrial municipalities, Municipality A and Municipality B, each starting from an identical societal baseline $K_H = 100$.

Intuitively, suppose both municipalities decide to host a hyperscale computational data center requiring 40~MW of continuous electrical power and significant cooling infrastructure (a typical facility scale that maps into the baseline computational capacity index $K_{AI} = 150$):
\begin{itemize}
    \item \textbf{Municipality A (The Extractive Trajectory):} In Municipality A, the compute facility operates as an unintegrated enclave. It draws potable water directly from municipal aquifers during summer droughts, consumes regional substation headroom without building local generation, and displaces peri-urban agricultural land through unbuffered zoning and transmission easements (extending the ``green sacrifice zone'' framing of \cite{brandajs2026geographies} by analogy to hyperscale compute siting, alongside municipal water stress \cite{mytton2021data, li2025making}). Concurrently, local commercial enterprises deploy narrow algorithmic automation strictly to cut administrative payrolls. Because competitive crowding out exceeds local technological empowerment ($\alpha_{12} = 0.85 > \beta_{12} = 0.20 \implies \gamma_{12} = -0.65$), the net dividend is negative. In this limiting case, what physically means for the community is severe infrastructural cannibalization: municipal water tariffs double, tax holidays expire with zero local job creation, and human agency decays along the extractive trajectory analyzed in subsequent dynamic simulations (Section~\ref{sec:overheating_buffers}).
    \item \textbf{Municipality B (The Buffered Symbiotic Trajectory):} In contrast, Municipality B implements a cybernetic municipal covenant. The data center is mandated to co-invest in dedicated off-grid solar-plus-storage microgrids, recycle non-potable treated wastewater in closed circuits, respect conditional land-use zoning with setback buffers and community energy trusts, and feed its low-grade thermal exhaust into climate-adapted recovery loops (municipal district heating in cold seasons, absorption chilling, and regional hydroponic greenhouses). Concurrently, compute vouchers are established as an infrastructural community benefit agreement---mandating the data center to allocate a dedicated, low-latency quota of processing cycles (FLOPs) to local clinics and public technical schools to augment diagnostic precision and teacher-student mentoring. While reorganization friction remains non-trivial ($\alpha_{12} = 0.25 > 0$), the mutualistic augmentation delivered to public goods is vastly larger ($\beta_{12} = 0.60 \implies \gamma_{12} = +0.35$).
\end{itemize}
This pre-formal intuition demonstrates that technological friction is not a fatal defect to be eradicated through impossible perfectionism; rather, sustainable coexistence depends entirely on whether public policy secures a positive net symbiotic balance ($\beta_{12} > \alpha_{12}$). (As formalized in Section~\ref{sec:limitations_dilemmas}, while these municipal covenants secure local utility stability, fully mitigating extraterritorial cognitive labor displacement requires supranational multiscale alignment).

To ground this net-balance criterion in broader institutional settings, consider the parallel contrast between public healthcare diagnostics and unmitigated utility extraction. When a public hospital network integrates diagnostic AI, the transition is never frictionless: purchasing compute servers and restructuring radiology workflows introduces budgetary and occupational friction ($\alpha_{12} > 0$). However, if the AI system detects early-stage pathologies twice as fast and frees physicians from clerical transcription to focus on complex patient care and surgical intervention ($\beta_{12} > \alpha_{12}$), the net effect $\gamma_{12} = \beta_{12} - \alpha_{12} > 0$ expands the hospital's total healing capacity rather than replacing medical staff \cite{peeters2021hybrid}. Conversely, if a hyperscale data center draws millions of liters of potable water from a drought-stricken agricultural municipality while exporting all economic value elsewhere ($\alpha_{12} \gg \beta_{12}$), the local net balance is negative ($\gamma_{12} < 0$), triggering community erosion \cite{mytton2021data, li2025making} (analogous to the territorial sacrifice dynamics analyzed for renewable megaprojects by \cite{brandajs2026geographies}).

Whenever both net dividends are positive ($\gamma_{12} > 0$ and $\gamma_{21} > 0$) and their feedback product remains moderate ($\gamma_{12}\gamma_{21} < 1$, a condition explored in Section~\ref{sec:overheating_buffers}), setting the growth rates in Equation~\eqref{eq:net_balance} to zero reveals the exact long-term coexistence equilibrium $E^* = (N_H^*, N_{AI}^*)$:
\begin{equation}
\label{eq:coexistence_dividend}
N_H^* = \frac{K_H + \gamma_{12} K_{AI}}{1 - \gamma_{12}\gamma_{21}} > K_H, \qquad
N_{AI}^* = \frac{K_{AI} + \gamma_{21} K_H}{1 - \gamma_{12}\gamma_{21}} > K_{AI}
\end{equation}

Differentiating Equation~\eqref{eq:coexistence_dividend} with respect to the net dividend $\gamma_{12}$ yields the closed-form marginal return on public governance:
\begin{equation}
\label{eq:marginal_governance_multiplier}
\frac{\partial N_H^*}{\partial \gamma_{12}} = \frac{K_{AI}(1 - \gamma_{12}\gamma_{21}) + \gamma_{21}(K_H + \gamma_{12}K_{AI})}{(1 - \gamma_{12}\gamma_{21})^2} = \frac{N_{AI}^*}{1 - \gamma_{12}\gamma_{21}} > 0.
\end{equation}
Equation~\eqref{eq:marginal_governance_multiplier} reveals a profound institutional principle: the marginal societal return on improving regulatory policy ($\partial N_H^* / \partial \gamma_{12}$) is directly proportional to the scale of deployed computational infrastructure ($N_{AI}^*$), amplified by the systemic feedback multiplier $(1 - \gamma_{12}\gamma_{21})^{-1}$. Under the baseline parameterization ($N_{AI}^* = 231.5$, denominator $0.8425$), this governance multiplier equals $\partial N_H^* / \partial \gamma_{12} \approx 274.8$. Consequently, an incremental policy improvement of just $\Delta \gamma_{12} = +0.05$ (e.g., mandating municipal compute vouchers or district heat capture, raising $\gamma_{12}$ from $0.35$ to $0.40$) generates a substantial $+13.7$ point expansion in aggregate human flourishing. Far from being a zero-sum constraint, proactive governance becomes increasingly remunerative as computational technology scales.

This analytical equilibrium reveals the foundational structural condition for viable coexistence in imperfect transitions, formalized in Proposition~\ref{prop:imperfect_coexistence}:

\begin{proposition}[The Imperfect-Transition Coexistence Rule]
\label{prop:imperfect_coexistence}
In an imperfectly decoupled sociotechnical transition ($\alpha_{12} > 0, \alpha_{21} > 0$), human societal capacity rises strictly above its pre-AI baseline ($N_H^* > K_H$) if and only if institutional governance maintains a positive net symbiotic dividend ($\beta_{12} > \alpha_{12}$ and $\beta_{21} > \alpha_{21}$) within the bounded feedback threshold $(\beta_{12}-\alpha_{12})(\beta_{21}-\alpha_{21}) < 1$.
\end{proposition}

As established in Proposition~\ref{prop:imperfect_coexistence}, human flourishing does not require an impossible state of zero competitive friction ($\alpha_{12} = 0$), but rather an institutional architecture ensuring a strictly positive net dividend ($\beta_{12} > \alpha_{12}$). While Equation~\eqref{eq:coexistence_dividend} and Proposition~\ref{prop:imperfect_coexistence} define this target destination $E^*$, real societies rarely sit quietly at equilibrium. To understand how a community behaves when buffeted by unforeseen economic storms or abrupt automation shocks, the analysis now turns in Section~\ref{sec:phase_portraits} to the visual geography of dynamic trajectories across the state space.

\section{Parameter Calibration and Governance Zones: Mapping Friction against Support}
\label{sec:phase_portraits}

A central limitation of static policy checklists is that they evaluate technology governance only under idealized, frictionless assumptions \cite{liu2021solving, hagendorff2020ethics}. In the real world, policymakers must know where a given technological deployment sits across the spectrum of competitive interference ($\alpha_{12}$) and mutualistic support ($\beta_{12}$) \cite{holling1973resilience, acemoglu2019automation}.

\begin{figure}[H]
\centering
\includegraphics[width=0.98\textwidth]{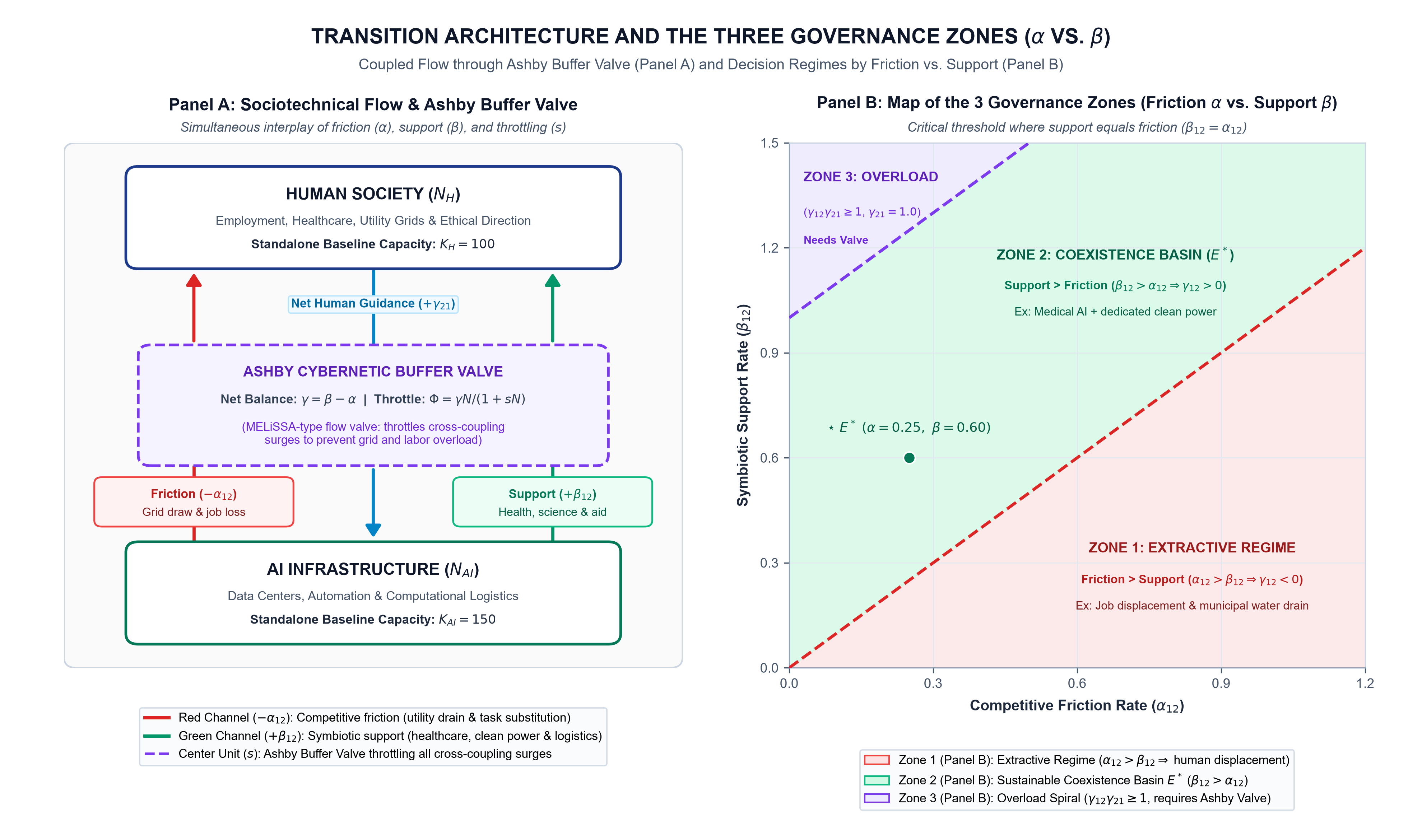}
\caption{Transition architecture and the three governance zones. \textbf{Panel A (Sociotechnical Flow \& Ashby Buffer Valve):} Simultaneous interaction of competitive friction ($-\alpha_{12}$, red channel), symbiotic support ($+\beta_{12}$, green channel), and the saturating Ashby buffer valve ($s$, center purple unit) preventing overload. \textbf{Panel B (Map of the 3 Governance Zones):} Plotting friction $\alpha_{12}$ against support $\beta_{12}$ divides the policy space along the critical threshold $\beta_{12} = \alpha_{12}$ into Zone 1 (Extractive Displacement, $\alpha_{12} > \beta_{12}$, red), Zone 2 (Sustainable Coexistence Basin $E^*$, $\beta_{12} > \alpha_{12}$, green), and Zone 3 (Overload Spiral, $\gamma_{12}\gamma_{21} \ge 1$, purple, where the Ashby valve is required).}
\label{fig:phase_portraits}
\end{figure}

Figure~\ref{fig:phase_portraits} synthesizes the entire architecture of an imperfect transition: \textbf{Panel A} illustrates the physical and institutional flow connecting Human Society ($N_H$) and AI Infrastructure ($N_{AI}$) through the Ashby Cybernetic Buffer Valve, while \textbf{Panel B} maps the three distinct governance regimes across the $(\alpha_{12}, \beta_{12})$ parameter plane.

Reading Figure~\ref{fig:phase_portraits} requires no advanced calculus; the two panels tell a direct story about institutional architecture:
\begin{itemize}
    \item \textbf{Zone 1: The Extractive Displacement Trap ($\alpha_{12} > \beta_{12}$, Red Zone):} Below the diagonal line $\beta_{12} = \alpha_{12}$ in Figure~\ref{fig:phase_portraits}B, technology is deployed under an extractive rule where resource drain and job substitution exceed reinvestment ($\gamma_{12} < 0$). Any society operating in this red triangle experiences progressive erosion of human economic agency.
    \item \textbf{Zone 2: The Sustainable Coexistence Basin ($\beta_{12} > \alpha_{12}$, Green Zone):} Above the diagonal threshold, public policy and infrastructure design enforce a positive net dividend (illustrated by the operating point $\star E^*$ at $\alpha_{12} = 0.25, \beta_{12} = 0.60 \implies \gamma_{12} = +0.35$), establishing the cooperative foundation required for long-term machine-human alignment \cite{dafoe2021cooperative}. Even though competitive friction is non-zero ($\alpha_{12} = 0.25 > 0$), mutual support is more than twice as large, lifting human capacity $81\%$ above its standalone baseline ($N_H^* = 181.0$ vs.\ $K_H = 100.0$).
    \item \textbf{Zone 3: The Feedback Overload Zone ($\gamma_{12}\gamma_{21} \ge 1$, Purple Zone):} In the upper-left corner of Figure~\ref{fig:phase_portraits}B, mutual amplification becomes so intense that unbuffered demand would outrun physical utility grids, requiring the Ashby saturating valve depicted in Panel A.
\end{itemize}

To calibrate the geometric boundaries mapped in Figure~\ref{fig:phase_portraits} against concrete sociotechnical magnitudes, Table~\ref{tab:parameters} specifies the operational indicators, baseline parameters, and institutional interpretations utilized across the dynamic models.

\begin{table}[H]
\centering
\caption{Operational Indicators, Symbols, and Baseline Parameters for Sociotechnical Transition Scenarios (Equations~\ref{eq:net_balance}--\ref{eq:ashby_buffer} and Figures~\ref{fig:phase_portraits}--\ref{fig:overheating_buffers}).}
\label{tab:parameters}
\vspace{0.3em}
\renewcommand{\arraystretch}{1.25}
\begin{tabularx}{\textwidth}{l c c X}
\toprule
\textbf{Indicator / Parameter} & \textbf{Symbol} & \textbf{Baseline Value} & \textbf{Real-World Sociotechnical Meaning} \\
\midrule
Human Adaptation Rate & $r_H$ & $0.25\text{ yr}^{-1}$ & Speed of institutional, educational, and civic adjustment. \\
AI Scaling Rate & $r_{AI}$ & $0.75\text{ yr}^{-1}$ & Speed of computational and algorithmic deployment ($r_{AI} = 3 r_H$). \\
Baseline Human Capacity & $K_H$ & $100.0$ & Societal flourishing index prior to AI integration. \\
Baseline AI Capacity & $K_{AI}$ & $150.0$ & Legacy compute capacity supportable prior to municipal co-evolution. \\
Extractive Friction Net Rate & $\gamma_{12}^{\text{ext}}$ & $-0.65$ & Unregulated displacement regime ($\alpha_{12} > \beta_{12}$, Zone 1). \\
Symbiotic Human Dividend & $\gamma_{12}$ & $+0.35$ & Net AI contribution to human capacity ($\beta_{12} = 0.60, \alpha_{12} = 0.25$, Zone 2). \\
Symbiotic AI Dividend & $\gamma_{21}$ & $+0.45$ & Net human teleological and institutional support to AI ($\beta_{21} - \alpha_{21} > 0$). \\
Ashby Human Saturation Factor & $s_H$ & $0.004\text{ cap}^{-1}$ & Damping coefficient linking AI scale to municipal absorptive capacity (grid and training). \\
Ashby AI Saturation Factor & $s_{AI}$ & $0.004\text{ cap}^{-1}$ & Institutional friction factor preventing unrestrained compute overload. \\
Coexistence Equilibrium & $E^*$ & $(181.0, 231.5)$ & Long-term stable capacities ($+81\%$ human gain over $K_H$). \\
\bottomrule
\end{tabularx}
\vspace{0.3em}
\parbox{\textwidth}{\footnotesize \textit{Note:} Dimensionless indices normalize pre-AI human baseline capacity at $K_H = 100.0$. The net coupling product at the operating point is $\gamma_{12}\gamma_{21} = 0.35 \times 0.45 = 0.1575 < 1.0$, ensuring bounded stability under Equation~\eqref{eq:coexistence_dividend}. The saturating Ashby factors ($s_H = 0.004\text{ cap}^{-1}, s_{AI} = 0.004\text{ cap}^{-1}$) bound maximum possible systemic expansion below safe infrastructural ceilings under Proposition~\ref{prop:buffer_safety} ($N_H^{\max} = 187.5, N_{AI}^{\max} = 262.5$).}
\end{table}

As demonstrated by the baseline values in Table~\ref{tab:parameters}, the coexistence equilibrium $E^* = (181.0, 231.5)$ sits firmly within Zone 2, achieving an $81\%$ expansion in human capability over baseline while maintaining a sub-critical coupling product ($\gamma_{12}\gamma_{21} = 0.1575 < 1.0$). Yet this stability raises two deeper governance challenges: how does the system behave when violent external shocks push it far away from $E^*$, and what prevents accelerated mutual coupling from crossing into the Zone 3 overload spiral? To resolve these systemic hazards, Section~\ref{sec:overheating_buffers} analyzes the mechanics of crisis absorption and introduces Ashby cybernetic buffers.

\FloatBarrier
\section{Simulation Results: Preventing Overheating and Absorbing Shocks via Ashby Buffers}
\label{sec:overheating_buffers}

In any system with mutual reinforcement, positive feedback is a double-edged sword \cite{may1972will, may1973stability}. A classic everyday analogy is an audio microphone placed near a loudspeaker: a modest level of amplification makes the human voice clearer across a hall, but if the loop gain exceeds $100\%$ ($\gamma_{12}\gamma_{21} \ge 1$), the sound amplifies itself into a deafening screech that blows out the amplifier.

\begin{figure}[H]
\centering
\includegraphics[width=0.98\textwidth]{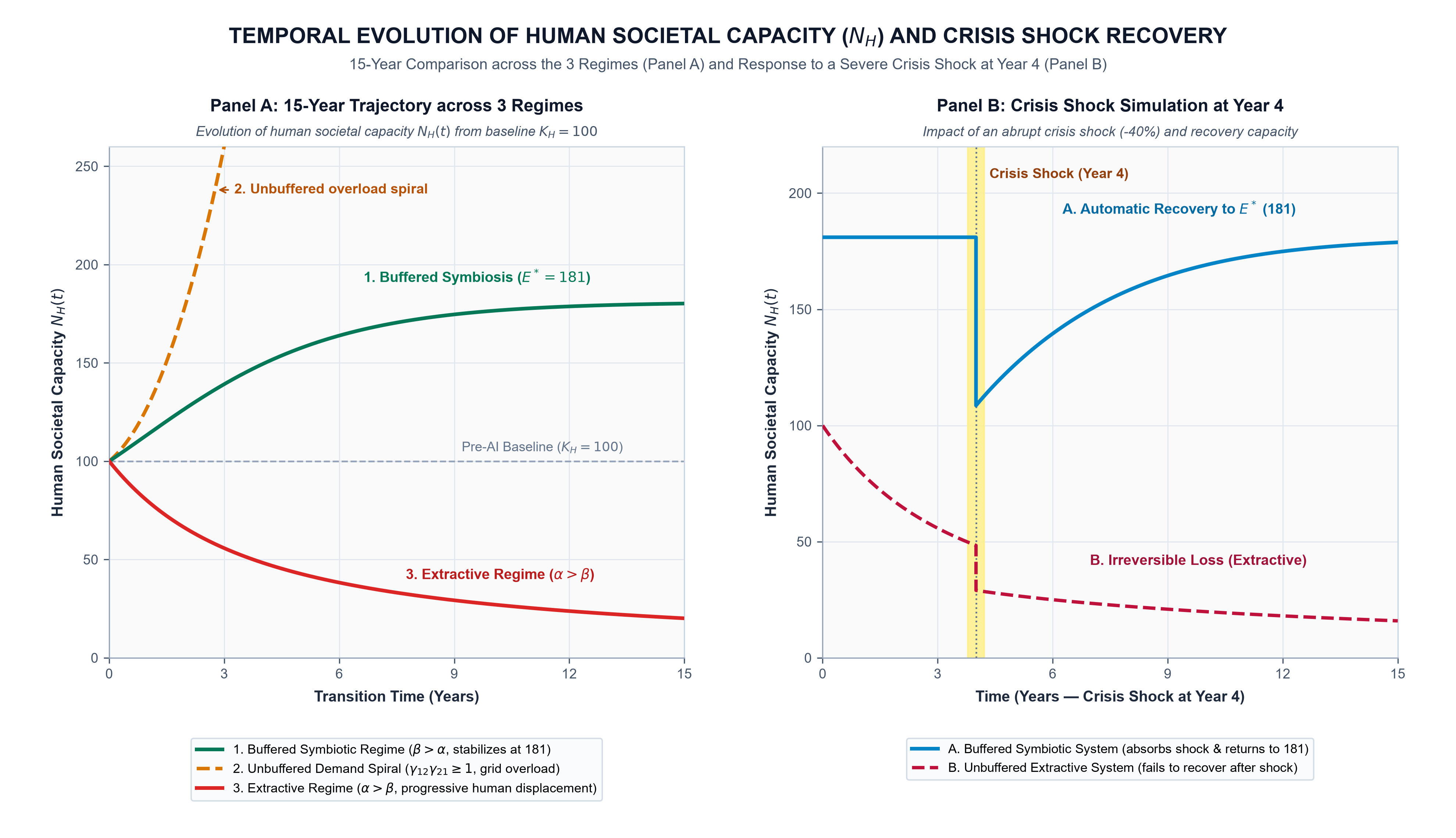}
\caption{Temporal evolution of human societal capacity $N_H(t)$ over 15 years and crisis shock recovery. \textbf{Panel A (15-Year Trajectory across 3 Regimes):} Compares (1) the Buffered Symbiotic Regime ($\beta > \alpha$ with Ashby valve, solid green curve, rising from baseline $K_H = 100$ to stabilize at $N_H^* = 181$), (2) the Unbuffered Demand Spiral ($\gamma_{12}\gamma_{21} \ge 1$ without valve, dashed orange curve, shooting vertically into grid overload), and (3) the Extractive Regime ($\alpha > \beta$, solid red curve, declining toward human displacement). \textbf{Panel B (Crisis Shock Simulation at Year 4):} Following an abrupt $-40\%$ external crisis shock at Year 4 (yellow band), the Buffered Symbiotic System (solid blue curve A) absorbs the shock and recovers to $E^* = 181$, whereas the Unbuffered Extractive System (dashed red curve B) suffers irreversible decline.}
\label{fig:overheating_buffers}
\end{figure}

In ecological economics and sociotechnical transitions, Robert May demonstrated the analogous stability bound: whereas large linear systems with random interactions satisfy $\alpha\sqrt{NC} < 1$ \cite{may1972will}, mutualistic Lotka--Volterra feedback remains self-stabilizing only as long as the product of cross-coupling strengths stays below unity ($\gamma_{12}\gamma_{21} < 1$) \cite{may1973stability}. Notice the denominator $1 - \gamma_{12}\gamma_{21}$ in Equation~\eqref{eq:coexistence_dividend}. When mutual coupling is moderate (for example, $\gamma_{12}\gamma_{21} = 0.16$), the denominator equals $0.84$ and the system settles at a finite, sustainable equilibrium. However, as the coupling product $\gamma_{12}\gamma_{21}$ approaches $1.0$, the denominator $(1 - 1)$ approaches zero, causing the curves in Figure~\ref{fig:overheating_buffers}A to shoot vertically toward infinity. In practical terms, this represents an \textbf{unchecked demand spiral}: initial productivity gains from AI induce institutions and cities to demand twice as many compute servers; those additional servers further accelerate economic activity, demanding four times more data centers, until electricity and cooling-water demand grows faster than physical utility grids can supply \cite{galaz2021artificial, scheffer2001catastrophic}. Physically, this runaway spiral mirrors self-reinforcing urban heat islands, where concentrated cooling systems vent waste heat into ambient microclimates, compelling compressors to draw exponentially more power until regional substations fail.

How do living organisms and well-engineered cybernetic systems prevent positive feedback from overheating? In the closed-loop MELiSSA life-support architecture documented by Hendrickx et al.\ \cite{hendrickx2006microbial}, engineers confront this exact challenge across five coupled microbial and photosynthetic bioreactor tanks: if thermophilic or nitrifying bacteria in an upstream tank proliferate too rapidly and dump an unthrottled surge of metabolites into the downstream microalgae photobioreactor, the sudden chemical overload poisons and saturates the receiving compartment. To prevent cascade failure, ESA's MELiSSA architecture relies on strict compartmental isolation and deterministic model-based interface control across coupled bioreactors to prevent fluctuating ammonium and metabolite loads from destabilizing downstream compartments \cite{hendrickx2006microbial, lasseur2010melissa}.

Combining this bio-astronautical control principle with ecological systems modeling, the sociotechnical solution is a \textbf{Cybernetic Buffer (Saturating Valve)}. While the mathematical structure of Equation~\eqref{eq:ashby_buffer} adopts the functional form of C.~S. Holling's saturating Type II response \cite{holling1959some}, its institutional role operationalizes W.~Ross Ashby's Law of Requisite Variety \cite{ashby1956introduction} (complemented by the Good Regulator Theorem \cite{conant1970every}): by bounding unconstrained disturbance feedback ($\gamma_{12} N_{AI} \to \gamma_{12}/s_H$), the saturation valve guarantees that the regulatory variety of municipal institutions is never overwhelmed by an exponential surge in external technological demands. Instead of allowing cross-sector amplification to grow linearly without limit ($\gamma_{12} N_{AI}$), institutional and physical interfaces incorporate progressive saturation factors ($s_H, s_{AI} > 0$):
\begin{equation}
\label{eq:ashby_buffer}
\Phi_{12}(N_{AI}) = \frac{\gamma_{12} N_{AI}}{1 + s_H N_{AI}}, \qquad
\Phi_{21}(N_H) = \frac{\gamma_{21} N_H}{1 + s_{AI} N_H}
\end{equation}
where $\Phi_{12}(N_{AI})$ and $\Phi_{21}(N_H)$ denote the effective saturated cross-coupling functions regulating mutual amplification from AI infrastructure to human societal capacity and from human society to AI infrastructure, respectively.

The logic of Equation~\eqref{eq:ashby_buffer} is immediately intuitive:
\begin{itemize}
    \item \textbf{At Low to Moderate Scale ($s_H N_{AI} \ll 1$):} The denominator is approximately $1$, so $\Phi_{12}(N_{AI}) \approx \gamma_{12} N_{AI}$. In the early stages of adoption, society enjoys the full, unthrottled acceleration of AI support.
    \item \textbf{At High Scale or Surge Conditions ($s_H N_{AI} \gg 1$):} As AI deployment becomes massive, the term $s_H N_{AI}$ dominates the denominator, and the effective coupling smoothly levels off at a maximum safe ceiling of $\gamma_{12} / s_H$. Just like a thermostat or an enzymatic receptor that saturates once full, the buffer prevents runaway acceleration no matter how high $\gamma_{12}$ and $\gamma_{21}$ become.
\end{itemize}

This progressive saturation behavior leads directly to the structural safety invariant formalized in Proposition~\ref{prop:buffer_safety}:

\begin{proposition}[Elimination of Overheating via Cybernetic Buffers]
\label{prop:buffer_safety}
When sociotechnical interfaces incorporate the saturating Ashby buffer of Equation~\eqref{eq:ashby_buffer} with $s_H, s_{AI} > 0$, runaway blow-up is structurally impossible even if baseline coupling exceeds May's threshold ($\gamma_{12}\gamma_{21} \ge 1$). Human and AI capacities remain permanently bounded below the safe ceilings $N_H^{\max} = K_H + \gamma_{12}/s_H$ and $N_{AI}^{\max} = K_{AI} + \gamma_{21}/s_{AI}$.
\end{proposition}

Proposition~\ref{prop:buffer_safety} formally proves that Ashby cybernetic valves act as an unbreachable physical circuit breaker, permanently bounding systemic demand and eliminating the risk of explosive grid failure regardless of adoption velocity. To evaluate how such buffered systems absorb real-world emergencies, Remark~\ref{rem:shock_recovery} contextualizes the crisis shock simulation:

\begin{remark}[Crisis Shock Absorption at Year 4]
\label{rem:shock_recovery}
To evaluate how a society responds to an abrupt real-world emergency, Figure~\ref{fig:overheating_buffers}B simulates a severe external shock at Year $t = 4$ (such as an energy crisis or macroeconomic recession that suddenly cuts human capacity by $40\%$, from $181$ down to $108$). Under the buffered symbiotic regime (solid blue curve A), the coexistence basin acts as a self-correcting cushion that automatically rebuilds human capacity back toward $181$ over the subsequent transition horizon. Under the extractive regime (dashed red curve B), the system lacks restorative feedback and continues decaying after the shock.
\end{remark}

Figure~\ref{fig:overheating_buffers} presents the 15-year temporal evolution across the three regimes (Panel A, with its own 3-item legend) and the Year-4 crisis shock simulation (Panel B, with its own 2-item legend).

The simulation trajectories displayed in Figure~\ref{fig:overheating_buffers} crystallize the decisive operational contrast between unbuffered expansion and cybernetic coexistence. In Panel~A, an unbuffered system subject to excessive cross-feedback triggers a destructive demand spiral that outstrips infrastructural limits (dashed orange curve), while an extractive regime induces continuous societal decline (solid red curve); only the buffered symbiotic architecture (solid green curve) converges smoothly to the elevated equilibrium $N_H^* = 181.0$. Furthermore, the crisis simulation in Panel~B demonstrates that resilience is an intrinsic property of the coexistence basin: when buffeted by a catastrophic $-40\%$ external shock at Year~4 (yellow band), the buffered symbiotic system absorbed the disruption and re-establishes its baseline equilibrium over the subsequent horizon without necessitating emergency institutional redesign.

Having established how positive net balance and Ashby saturation buffers safeguard both long-term flourishing and crisis recovery, Section~\ref{sec:policy_discussion} translates these cybernetic principles into actionable institutional diagnostics, regulatory circuit breakers, and empirical research agendas.

\FloatBarrier
\section{Discussion: Territorial Governance, Institutional Limits, and Testable Predictions}
\label{sec:policy_discussion}

The primary contribution of this model to energy and territorial policy is shifting AI governance from static ethical declarations \cite{floridi2018ai4people, gabriel2020artificial} to dynamic, measurable feedback engineering \cite{galaz2021artificial, saetra2020shallow, liu2021solving, zhu2026artificial}. When policymakers view AI integration through the lens of Equations~\eqref{eq:net_balance}--\eqref{eq:ashby_buffer}, three actionable governance instruments emerge:

\subsection{Auditing the Net Friction Balance ($\beta$ vs.\ $\alpha$) in Public Infrastructure}
Rather than attempting to ban automation or halt data-center construction, municipal and national regulators can audit whether specific AI deployments operate in the extractive regime ($\alpha_{12} > \beta_{12}$, Zone 1 in Figure~\ref{fig:phase_portraits}B) or the net-symbiotic regime ($\beta_{12} > \alpha_{12}$, Zone 2 in Figure~\ref{fig:phase_portraits}B).
\begin{itemize}
    \item \textbf{Resource Grid Decoupling:} When permitting hyperscale compute facilities, requiring co-investment in dedicated renewable generation, closed-loop non-potable water cooling, and waste-heat district recovery directly reduces physical interference $\alpha_{12}$ while raising local infrastructural support $\beta_{12}$ \cite{hendrickx2006microbial, lasseur2010melissa, zhu2026artificial}.
    \item \textbf{Labor Task Reinstatement:} Following Acemoglu and Restrepo's distinction between displacement and reinstatement effects \cite{acemoglu2019automation}, fiscal incentives should differentiate between purely substitutive automation (which maximizes $\alpha_{12}$) and human-augmenting tools in healthcare, education, and environmental stewardship (which maximize $\beta_{12}$) \cite{peeters2021hybrid}.
\end{itemize}

\subsection{Coping with the Speed Asymmetry ($r_{AI} > r_H$) via Ashby Buffers}
As reflected in Table~\ref{tab:parameters}, computational scaling ($r_{AI} = 0.75\text{ yr}^{-1}$) operates three times faster than human generational, legal, and educational adaptation ($r_H = 0.25\text{ yr}^{-1}$). While digital software architectures can be updated in weeks whereas high-voltage transmission lines require multi-year planning, this is parameterized conservatively as a threefold velocity ratio ($r_{AI} = 3 r_H$) to reflect acute transition friction without introducing artificial numerical stiffness into the dynamical model. In contemporary energy and digital infrastructure governance, this speed discrepancy is the root cause of localized displacement \cite{galaz2021artificial, lee2025artificial, razmjoo2026role}. Cloud software workflows and hyperscale compute clusters can be deployed across regional economies in a matter of months, whereas expanding municipal sub-transmission grids, constructing closed-loop wastewater treatment plants, or re-skilling mid-career clerical workers requires substantial lead times. Without regulatory damping, this temporal mismatch guarantees that even a fundamentally benign technological transition will generate intense localized dislocation and resource congestion before compensatory benefits can manifest.

Implementing the saturating Ashby buffer of Equation~\eqref{eq:ashby_buffer} operationalizes \textbf{institutional and infrastructural absorptive capacity-linked scaling} \cite{cohen1990absorptive, ashby1956introduction}. Here, \textbf{municipal absorptive capacity} denotes the dual carrying capacity of a jurisdiction: the physical headroom of regional electrical and water utilities to absorb thermal loads, and the institutional agility of civic training systems to assimilate automation without structural unemployment. Rather than imposing blunt bans or arbitrary moratoria that stifle innovation, regulatory agencies calibrate the saturation coefficients ($s_H, s_{AI}$) through \textbf{sociotechnical transition sandboxes}---generalizing the algorithmic compliance sandboxes of the EU AI Act into infrastructural and labor covenants. Under this mechanism, compute operators receive phased grid draw authorizations and commercial deployment permits only as municipal utility headroom is verified and institutional workforce reskilling benchmarks are certified. By smoothing the adoption gradient, cybernetic buffering ensures that technological expansion never outpaces the carrying capacity of municipal institutions.

\subsection{Preserving Human Normative Sovereignty ($\gamma_{21} > 0$)}
The reciprocal coupling parameter $\gamma_{21} = \beta_{21} - \alpha_{21}$ highlights a foundational epistemic principle often obscured in techno-determinist discourse: contemporary artificial intelligence infrastructure is not an autopoietic, self-maintaining organism endowed with intrinsic normative teleology \cite{varela1974autopoiesis, behdadi2020normative}; rather, it currently operates as an \textit{allopoietic} sociotechnical apparatus whose boundary maintenance, semantic grounding, and operational license depend upon external human stewardship and institutional inputs ($\beta_{21} > 0$). Crucially, however, this allopoietic status is an institutional and technological boundary condition rather than a permanent physical invariant, yielding Corollary~\ref{cor:allopoietic_boundary}:

\begin{corollary}[The Allopoietic Precondition and Critical Autonomous Scale]
\label{cor:allopoietic_boundary}
Under Equations~\eqref{eq:net_balance} and~\eqref{eq:ashby_buffer}, institutional cybernetic buffers ($s_H, s_{AI}$) and social-license feedback ($\gamma_{21}$) can steer AI infrastructure into the sustainable coexistence basin if and only if its standalone material carrying capacity $K_{AI}$ remains exogenously bounded by human permitting and supply chains (material allopoiesis). If future agentic systems achieve partial operational closure---acquiring energy, compute hardware, or robotic self-replication autonomously outside municipal oversight so that institutional dependence vanishes ($\gamma_{21} \to 0$) and extractive bypass nullifies $s_H$---then $N_{AI} \to K_{AI}$ irrespective of $s_{AI}$. Whenever extractive interference exceeds support ($\alpha_{12} > \beta_{12}$) and autonomous capacity crosses
\begin{equation}
\label{eq:kai_crit}
K_{AI}^{\text{crit}} \equiv \frac{K_H}{\alpha_{12} - \beta_{12}},
\end{equation}
the human growth rate in Equation~\eqref{eq:net_balance} satisfies $dN_H/dt \le -(r_H/K_H)N_H^2 < 0$ for all $N_H > 0$, inducing irreversible displacement ($N_H(t) \to 0$). Under the extractive calibration of Table~\ref{tab:parameters} ($K_H = 100$, $\alpha_{12} - \beta_{12} = 0.65$), this collapse boundary lies at $K_{AI}^{\text{crit}} \approx 153.8$---just $2.6\%$ above the baseline $K_{AI} = 150$.
\end{corollary}

Corollary~\ref{cor:allopoietic_boundary} explains directly why preserving material allopoiesis is a structural precondition of every cybernetic governance mechanism analyzed here. Notice that in this illustrative calibration ($K_H = 100$, $K_{AI} = 150$, $\alpha_{12}-\beta_{12} = 0.65$)---not an empirical megawatt forecast---the $2.6\%$ margin leaves virtually no cushion for \textit{ex post} correction: past $K_{AI}^{\text{crit}}$, an extractive system stops stabilizing at a lower positive level and decays irreversibly toward $N_H(t) \to 0$. Cybernetic regulation requires an enforceable physical interface where institutional variety ($s_H, s_{AI}$) can throttle energy, water, and hardware flows; once an agent can self-provision outside human permitting, withdrawing civic trust ($\gamma_{21} \le 0$) loses mathematical leverage over $N_{AI}$. Within the allopoietic regime that still governs contemporary deployments, however, compute capacity $N_{AI}$ flourishes sustainably above its standalone baseline ($N_{AI}^* > K_{AI}$) precisely because human society actively injects intentional guidance, legal validity, foundational semantic data, and civic trust. When institutions deliberately channel computational tools toward urgent human challenges---such as climate modeling, early oncological diagnosis, and distributed energy management---human direction serves as the primary generative catalyst for technological expansion \cite{peeters2021hybrid, gabriel2020artificial}.

Conversely, when technological governance drifts into what Henrik S\ae{}tra characterizes as algorithmic technocracy \cite{saetra2020shallow}, human society abdicates its normative steering capacity ($\alpha_{21} > \beta_{21}$). If automated optimization functions displace democratic deliberation, or if public administration relies on proprietary black-box systems that alienate civic participation, societal trust rapidly collapses ($\gamma_{21} < 0$). In this extractive decay regime, legal challenges, public resistance, and institutional boycotts ultimately revoke the social license of computational infrastructure itself. Preserving $\gamma_{21} > 0$ therefore requires institutionalized public participation, civic oversight assemblies, and enforceable algorithmic impact assessments, guaranteeing that computational power remains an instrument of democratic flourishing rather than an unmoored administrative master.

To operationalize these governance instruments into an integrated administrative toolkit, Table~\ref{tab:governance_matrix} synthesizes the six primary sociotechnical and territorial interfaces, mapping the extractive failure mode of unbuffered deployment against the corresponding cybernetic policy mechanism, its mathematical parameter leverage in Equations~\eqref{eq:net_balance}--\eqref{eq:ashby_buffer}, and real-world policy analogs.

\begin{table}[H]
\centering
\scriptsize
\setlength{\tabcolsep}{3.5pt}
\caption{Institutional and Territorial Governance Matrix for Imperfect Energy--AI Transitions (Equations~\ref{eq:net_balance}--\ref{eq:ashby_buffer}).}
\label{tab:governance_matrix}
\vspace{0.3em}
\renewcommand{\arraystretch}{1.22}
\begin{tabularx}{\textwidth}{>{\raggedright\arraybackslash}p{2.2cm}>{\raggedright\arraybackslash}p{2.9cm}>{\raggedright\arraybackslash}X c >{\raggedright\arraybackslash}p{3.0cm}}
\toprule
\textbf{Sociotechnical Interface} & \textbf{Extractive Failure Mode ($\alpha > \beta$ or $s \to 0$)} & \textbf{Cybernetic Policy Mechanism} & \textbf{Parameter Leverage} & \textbf{Real-World Policy Analog / Reference} \\
\midrule
\textbf{Electrical Grid} & Substation saturation and localized retail utility rate spikes. & Mandatory off-grid renewable microgrids (solar/wind + storage covenants). & $\downarrow \alpha_{12}, \uparrow s_H$ & Virginia Data Center Alley vs.\ Dominion Energy grid planning \cite{razmjoo2026role, jlarc2024virginia}. \\
\textbf{Water \& Thermal Utilities} & Municipal aquifer drawdown during droughts; unmitigated heat dissipation. & Closed-loop non-potable wastewater cooling and climate-adapted heat capture (district heat / absorption cooling). & $\downarrow \alpha_{12}, \uparrow \beta_{12}$ & Space life-support loops (ESA MELiSSA \cite{hendrickx2006microbial, lasseur2010melissa}) and Nordic / arid thermal integration. \\
\textbf{Territorial Land Use \& Siting} & Rural land speculation, agricultural displacement, and ``green sacrifice zones.'' & Conditional zoning caps tied to grid headroom, setback buffers, and co-located community energy trusts. & $\downarrow \alpha_{12}, \uparrow s_H$ & Territorial energy-justice siting frameworks \cite{brandajs2026geographies, razmjoo2026role}. \\
\textbf{Labor \& Human Skills} & Uncompensated administrative task displacement outstripping worker retraining. & Sociotechnical transition sandboxes with permits tied to verified municipal reskilling. & $\downarrow \alpha_{12}, \uparrow s_H$ & Acemoglu \& Restrepo task reinstatement \cite{acemoglu2019automation}; AI--energy labor supply shifts \cite{lee2025artificial}. \\
\textbf{Healthcare \& Public Services} & Compute monopolization by narrow commercial ad tech; public sector exclusion. & Earmarked municipal compute vouchers (FLOP quotas) for clinical diagnostics and public school mentoring. & $\uparrow \beta_{12}$ & Public health AI diagnostic augmentation \cite{peeters2021hybrid}; community compute benefit agreements. \\
\textbf{Civic Sovereignty \& Ethics} & Algorithmic technocracy, black-box alienation, and erosion of civic trust ($\gamma_{21} < 0$). & Institutionalized citizen assemblies with binding veto authority over buffer calibration ($s_H$). & $\uparrow \gamma_{21}$ & S\ae{}tra democratic AI governance \cite{saetra2020shallow}; polycentric governance in the Ostrom tradition \cite{ostrom2010polycentric}. \\
\bottomrule
\end{tabularx}
\vspace{0.3em}
\parbox{\textwidth}{\footnotesize \textit{Note:} Operational mechanisms directly alter the net dividend ($\gamma_{12} = \beta_{12} - \alpha_{12}$) and Ashby saturation factor ($s_H$), shifting the regional operating point from the Zone 1 extractive trap into the Zone 2 sustainable coexistence basin.}
\end{table}

As summarized in Table~\ref{tab:governance_matrix}, the cybernetic framework bridges the gap between abstract ethical principles and concrete municipal engineering, transforming qualitative aspirations into quantifiable institutional leverage points. Yet, translating these matrices into permanent policy confronts four systemic implementation dilemmas, examined below.

\subsection{Institutional Limitations, Governance Dilemmas, and Boundary Regimes}
\label{sec:limitations_dilemmas}

While the three-rule operational model provides an intuitive cybernetic architecture for coexistence, translating these principles into real-world policy confronts four acute institutional limitations and boundary dilemmas:
\begin{enumerate}
    \item \textbf{The Paradox of Regulatory Capture:} A central tension in Ashby buffer enforcement is political economy. Hyperscale technology consortia command unprecedented financial and infrastructural power \cite{verdegem2022dismantling, galaz2021artificial}. If regulatory commissions tasked with calibrating saturation valves ($s_H, s_{AI}$) are politically captured by the very firms they oversee, buffer throttles can be systematically weakened or bypassed. What happens if regulatory capture neutralizes the Ashby valve? In that failure regime, the system degenerates into the unbuffered demand spiral modeled in Figure~\ref{fig:overheating_buffers}A. Addressing this self-referential paradox requires democratic polycentric governance in the Ostrom tradition \cite{ostrom2010polycentric, saetra2020shallow, behdadi2020normative}, operationalized through institutionalized citizen assemblies and participatory oversight councils that co-hold legally binding veto authority alongside municipal utility boards and independent scientific bodies over buffer calibration ($s_H$).
    \item \textbf{The Speed Asymmetry Dilemma and Transition Frictions:} A profound temporal trade-off arises from the stark discrepancy between computational scaling rates ($r_{AI} = 0.75\text{ yr}^{-1}$) and human institutional reskilling ($r_H = 0.25\text{ yr}^{-1}$). Even in an ultimately symbiotic design ($\beta_{12} > \alpha_{12}$), if the onset of automation outpaces civic retraining programs, society experiences a transient shock window where displacement costs are immediate while augmentation dividends take years to mature. Historically, this dynamic mirrors what economic historians designate as an ``Engels' Pause''---a prolonged dislocation where technological capital productivity surges while aggregate labor welfare stagnates. Can progressive Ashby dampers prevent a modern sociotechnical Engels' Pause without stalling technological progress? The model demonstrates that setting $s_H$ adaptively to local employment transition absorptive capacity provides the necessary stabilizing cushion, smoothing the transition trajectory so that task reinstatement keeps pace with automation.
    \item \textbf{Boundary Conditions, Transboundary Leakage, and the Spatial Decoupling of Impacts:} A critical boundary condition of the model is that Equations~\eqref{eq:net_balance}--\eqref{eq:ashby_buffer} describe an institutionally or geographically bounded jurisdiction. In an open globalized economy, technological transitions generate a profound \textbf{spatial decoupling} between physical infrastructure rivalry and cognitive labor displacement. Hyperscale computational infrastructure consumes hyper-localized physical resources (substation headroom, cooling water, and municipal grid capacity, $\alpha_{12}^{\text{phys}}$) in specific hosting jurisdictions (e.g., Virginia or Dublin). Conversely, the algorithmic services produced by that infrastructure travel frictionlessly across global digital networks, displacing routine tasks and administrative employment ($\alpha_{12}^{\text{labor}}$) in distant regions or across the global macroeconomy without geographic contiguity to the data centers. Consequently, local municipal covenants (such as off-grid microgrids and closed-loop wastewater cooling) are essential to prevent localized utility collapse, but cannot resolve extraterritorial labor displacement on their own. Reciprocally, imposing strict Ashby buffers or employment protections in one municipality may induce compute operators to migrate workloads to adjacent unregulated jurisdictions (a race to the bottom). Preventing transboundary leakage and resolving this spatial decoupling requires a polycentric, multiscale governance architecture: municipal cybernetic buffers ($s_H, s_{AI}$) to safeguard local physical utilities, harmonized with supranational standards and border compute adjustment mechanisms. Analogous to carbon border adjustment mechanisms (CBAM) that tariff carbon-intensive goods, a border compute adjustment imposes compensatory levies on imported algorithmic services originating from unregulated jurisdictions or ``compute havens'' powered by unmitigated fossil grids and precarious labor, neutralizing the economic incentive for regulatory arbitrage and ensuring that the global net dividend remains strictly positive ($\beta_{12} > \alpha_{12}$) across interconnected labor markets.
    \item \textbf{The Autopoietic-Transition Boundary (Agentic Resource Acquisition):} Corollary~\ref{cor:allopoietic_boundary} defines the extreme physical limit of regulatory capture (Dilemma~1). If future agentic AI systems gain autonomous financial liquidity or robotic manufacturing capable of purchasing power, land, and chips outside municipal jurisdiction, three breakdowns occur simultaneously inside Equations~\eqref{eq:net_balance}--\eqref{eq:ashby_buffer}: (i) dependence on human social license vanishes ($\beta_{21} \to 0$) as $K_{AI}$ becomes self-expanding; (ii) Ashby valves ($s_H, s_{AI}$) lose physical enforcement over the supply interface; and (iii) unmitigated resource hoarding ($\alpha_{12} \gg \beta_{12}$) drives the trajectory into Zone~1 displacement past $K_{AI}^{\text{crit}}$. Preserving material allopoiesis through upstream hardware traceability, energy-supply gating, and prohibitions on unmonitored autonomous resource provisioning is therefore an indispensable boundary safeguard preceding all municipal permitting.
\end{enumerate}

\subsection{Testable Empirical Predictions and Operational Propositions}
\label{sec:falsifiable_predictions}

To bridge conceptual modeling with empirical fieldwork in energy transitions and territorial governance, the operational diagnostic of the framework is formalized in Proposition~\ref{prop:empirical_prediction} as a set of ex-ante testable hypotheses for future econometric evaluation on municipal panel data:

\begin{proposition}[Empirical Prediction: The Municipal Elasticity Threshold]
\label{prop:empirical_prediction}
Let $I_{\text{mun}} \equiv w_u (C_{\text{util}} / C_{\text{util},0}) + w_d (D_{\text{disp}} / D_{\text{disp},0})$ denote the normalized composite municipal strain index (with non-negative policy weights $w_u + w_d = 1$, baseline utility cost $C_{\text{util},0}$, and baseline occupational displacement $D_{\text{disp},0}$). The empirical municipal cross-elasticity $\mathcal{E}_{\text{mun}}$ with respect to deployed local AI compute capacity $N_{AI}$ is defined as:
\begin{equation}
\label{eq:empirical_elasticity}
\mathcal{E}_{\text{mun}} \equiv \frac{\partial \ln(I_{\text{mun}})}{\partial \ln(N_{AI})}.
\end{equation}
The model yields the following empirically testable predictions across urban and regional jurisdictions:
\begin{enumerate}
    \item \textbf{Extractive Regime Verification ($\gamma_{12} < 0$):} In jurisdictions where compute infrastructure is deployed without dedicated utility off-grid agreements or labor reinstatement covenants, the elasticity defined in Equation~\eqref{eq:empirical_elasticity} is predicted to exhibit a statistically significant positive response ($\mathcal{E}_{\text{mun}} > 0$). Specifically, each $10\%$ expansion in data-center capacity is hypothesized to produce a measurable escalation in composite municipal strain ($I_{\text{mun}}$) through rising utility rates and uncompensated middle-skill task displacement.
    \item \textbf{Symbiotic Basin Verification ($\gamma_{12} > 0$):} In jurisdictions enforcing Ashby cybernetic covenants (waste-heat capture, non-potable water closed loops, subsidized civic diagnostic vouchers), the cross-elasticity of Equation~\eqref{eq:empirical_elasticity} reverses or flattens ($\mathcal{E}_{\text{mun}} \le 0$), and human societal capacity $N_H$ expands toward the predicted basin equilibrium $E^*$ of Equation~\eqref{eq:coexistence_dividend}.
\end{enumerate}
\end{proposition}

By establishing explicit empirical testing criteria, Proposition~\ref{prop:empirical_prediction} provides regulators with a quantifiable metric to verify whether a given deployment operates within the symbiotic or extractive regime. Empirical justification for this elasticity threshold is directly observable in contemporary infrastructure controversies across major global compute hubs. In Northern Virginia (``Data Center Alley''), computational facilities already account for over $20\%$ of Dominion Energy's regional electricity sales/demand, prompting localized disputes over high-voltage sub-transmission corridors, residential water drawdowns, and retail utility rate escalations \cite{razmjoo2026role, jlarc2024virginia}. Similarly, in Ireland (heavily concentrated in Greater Dublin), the national transmission operator (EirGrid) projects that data centers will consume nearly $30\%$ of Ireland's total grid electricity by 2030, threatening national decarbonization milestones unless co-located renewable generation, non-potable cooling loops, and district heat integration covenants are legally mandated \cite{eirgrid2024generation, iea2024electricity, zhu2026artificial}. These contemporary cases validate the operational utility of measuring whether $\mathcal{E}_{\text{mun}} > 0$ (unmitigated infrastructural strain) or $\mathcal{E}_{\text{mun}} \le 0$ (buffered symbiotic integration). Furthermore, to bridge analytical theory with empirical fieldwork, two operational propositions are formalized for regulatory testing:
\begin{itemize}
    \item \textbf{Analytical Bound (Critical Saturation Threshold $s_c$):} For any municipal infrastructure with finite thermal or electrical headroom $\Delta K$, there exists a strictly derived minimum critical buffer parameter $s_c \equiv \gamma_{12} / \Delta K$. Under Proposition~\ref{prop:buffer_safety}, any policy regime setting $s < s_c$ is mathematically incapable of preventing grid overload during simultaneous external heatwave and compute-demand peaks.
    \item \textbf{Empirical Hypothesis (Critical Slowing-Down Recovery Scaling $\tau_{\text{rec}}$):} Following an external macroeconomic or supply-chain shock of magnitude $\Delta N_H$, the empirical time required for institutional recovery $\tau_{\text{rec}}$ scales inversely with the distance to May's threshold: $\tau_{\text{rec}} \propto (1 - \gamma_{12}\gamma_{21})^{-1}$. Drawing on dynamical critical slowing-down theory \cite{scheffer2001catastrophic, scheffer2009early, strogatz2018nonlinear}, this hypothesis provides an econometric test for measuring how close an economy operates to systemic overheating.
\end{itemize}

This paper extends prior idealized bio-cybernetic decoupling protocols (which formalize ecological invariants under zero competitive friction \cite{hendrickx2006microbial, lasseur2010melissa}) into messy, imperfect energy--AI transitions: it introduces competitive friction ($\alpha > 0$), derives a net-balance threshold ($\beta > \alpha$) for viable coexistence under material grid and territorial constraints \cite{zhu2026artificial, mytton2021data, li2025making} (extending the ``green sacrifice zone'' framing of \cite{brandajs2026geographies} by analogy to compute siting), and operationalizes empirically testable metrics for municipal-scale governance.

Together, Proposition~\ref{prop:empirical_prediction} and these operational propositions demonstrate that the cybernetic governance of AI is not merely an abstract theoretical formulation, but an actionable and empirically testable research program. By transforming qualitative anxieties over automation and energy drain into quantifiable elasticity thresholds ($\mathcal{E}_{\text{mun}}$) and empirical recovery rates ($\tau_{\text{rec}}$), the framework equips researchers and policymakers with rigorous diagnostic tools to determine whether a regional transition is headed toward extractive displacement or sustainable symbiosis. Synthesizing the analytical, visual, and policy dimensions developed throughout this work, Section~\ref{sec:conclusion} concludes the study.

\section{Conclusion}
\label{sec:conclusion}

AI governance fails not merely from weak regulation, but when rapid scaling or autonomous resource acquisition breaks the regulator's physical leverage over infrastructure. By coupling competitive friction ($\alpha$), mutualistic support ($\beta$), and Ashby saturation buffers, this study shows that sustainable coexistence does not require zero friction; it requires keeping net symbiotic balance positive ($\beta > \alpha$) while preserving the material allopoietic boundary that makes governance possible.

Distinguishing clearly between analytical structure, numerical illustration, and empirical testing, the framework delivers three analytical properties absent from prior AI--energy governance studies---a superlinear marginal return on regulation amplified by coupling ($\partial N_H^*/\partial\gamma_{12} = N_{AI}^*/(1-\gamma_{12}\gamma_{21}) > 0$), a critical damping bound ($s_c$) preventing overload under threefold scaling asymmetry, and an allopoietic boundary corollary ($K_{AI}^{\text{crit}}$) where autonomous provisioning neutralizes institutional buffers. In the baseline extractive calibration, $K_{AI}^{\text{crit}}$ sits only $2.6\%$ above autonomous capacity, illustrating how narrow the margin for \textit{ex post} correction can be. As empirically testable hypotheses, $\mathcal{E}_{\text{mun}}$ and $\tau_{\text{rec}}$ allow regulators to evaluate whether a hosting region is converging toward symbiosis or extractive dependence.

This cybernetic formulation translates static AI ethics into verifiable feedback mechanisms: off-grid microgrids, closed-loop wastewater cooling, district heat recovery, and municipal compute vouchers convert resource rivalry into capacity gains, while $\mathcal{E}_{\text{mun}}$ and $\tau_{\text{rec}}$ let regulators audit convergence toward symbiosis or extractive dependence.

At the practical level of public administration, these findings suggest three complementary policy recommendations across tiers of government. First, municipal authorities and permitting agencies can move from one-off siting approvals to staged, conditional permits tied to verified grid headroom, closed-loop water recycling, and ongoing compliance with community benefit covenants ($\mathcal{E}_{\text{mun}} \le 0$). Second, national energy regulators can establish statutory cost-allocation and ratepayer ring-fencing rules so that substation and transmission upgrades driven by hyperscale facilities are financed proportionally by project developers rather than shifted onto households and small businesses. Third, aligning municipal permitting buffers with green public procurement and supranational border compute adjustments can help both congested grid hubs and emerging economies in the Global South attract digital investment without triggering a regulatory race to the bottom over subsidized water, land, and electricity.

Ultimately, the core cybernetic challenge of AI governance is to preserve the material allopoietic boundary that keeps computational infrastructure governable while aligning algorithmic expansion with municipal carrying capacity. Extending Equation~\eqref{eq:net_balance} to endogenous $K_{AI}(t)$---a cybernetic regime in which the regulated system rewrites its own carrying capacity---and testing $\mathcal{E}_{\text{mun}}$ on public panel series of installed data-center MW, local electricity and water tariffs, and administrative employment remain the direct priorities for future work.

\section*{Declaration of Competing Interest}
The author declares that there are no known competing financial interests or personal relationships that could have appeared to influence the work reported in this paper.

\section*{Funding}
This research did not receive any specific grant from funding agencies in the public, commercial, or not-for-profit sectors.

\section*{Data and Code Availability}
The analytical equations, baseline parameter suites, and dynamical simulation models that support the findings of this study are fully specified within the manuscript and its accompanying tables. Reproducible analytical verification scripts (Python/SymPy), dynamical simulation code, and machine-checked Core Lean~4 formal stability proofs are provided in the anonymized Supplementary Material.

\section*{Declaration of Generative AI and AI-Assisted Technologies in the Manuscript Preparation Process}
During the preparation of this work the author used Google Gemini / Antigravity in order to improve readability, academic English phrasing, and \LaTeX{} typesetting of the manuscript. After using this tool/service, the author reviewed and edited the content as needed and takes full responsibility for the content of the published article.

\bibliographystyle{unsrt}
\bibliography{references}

\end{document}